\documentclass[preprint,11pt]{elsarticle}
\usepackage[T1]{fontenc}
\usepackage[utf8]{inputenc}
\usepackage{amsmath,amssymb,amsfonts,bm,mathtools}
\usepackage{graphicx,float,booktabs,tabularx,array,placeins}
\usepackage{siunitx}
\usepackage[inline]{enumitem}
\usepackage{xcolor,microtype}
\microtypesetup{expansion=false}
\PassOptionsToPackage{hyphens}{url}
\usepackage[hidelinks]{hyperref}
\usepackage[nameinlink,noabbrev]{cleveref}
\graphicspath{{figures/}}
\journal{Applied Energy}

\newcolumntype{Y}{>{\raggedright\arraybackslash}X}
\newcommand{\vect}[1]{\bm{#1}}
\newcommand{\rec}{\mathrm{rec}}
\newcommand{\supv}{\mathrm{sup}}
\newcommand{\app}{\mathrm{app}}

\floatstyle{ruled}
\newfloat{algorithm}{tbp}{loa}
\floatname{algorithm}{Algorithm}
\crefname{algorithm}{algorithm}{algorithms}
\Crefname{algorithm}{Algorithm}{Algorithms}

\begin{document}
\begin{frontmatter}
\title{Resilient Data Center Thermal Management: Cyberattacks and Real-Time Detection in Data-Center Cooling}
\author[]{Hannan Chen}
\author[]{Ali Mahboub Rad}
\author[]{Jie Zhang}
\address{The University of Texas at Dallas, Richardson, Texas, USA}

\begin{abstract}
The expansion of artificial intelligence and cloud services increases the need for secure, energy-efficient data-center cooling. However, false temperature readings or altered commands can change chiller power as the cooling plant responds, complicating attack assessment and detection. This paper develops a closed-loop evaluation framework and a method that pairs a physical detector (Physics multiview) with a graph-constrained predictor (Physics--Control Graph--VARX). Either can trigger an alarm; the graph model ranks likely attack targets at that instant. A simulation case study uses AlphaDataCenterCooling, a seven-day load and weather trace, and fourteen sensor and command attack scenarios, each simulated at four start times. We compare the pair with its individual components and with linear and nonlinear predictors. Results show that attacks can change aggregate chiller electric power in either direction, while physical diagnosis and temporal prediction provide complementary coverage. The proposed method detects 51 of 54 observable events and ranks an attacked variable among the top three in 49 of the 54.
\end{abstract}
\end{frontmatter}

\section{Introduction}
\label{sec:introduction}

\subsection{Background and motivation}

Artificial intelligence (AI) is playing an increasingly important role in economic activity, public services, and defense \cite{iea2025energyai,nato2024aistrategy}. Its expanding use increases demand for data-center computing capacity. These facilities consume substantial electricity and, depending on their cooling design, water, while converting most server electricity into heat. The International Energy Agency estimates that data centers worldwide used 485 TWh of electricity in 2025 and projects 950 TWh by 2030 \cite{iea2026key}.

Protecting this computing infrastructure requires securing both data centers and their supporting electricity, water, and communication systems. Failures or cyber compromises along this chain can waste resources, damage equipment, or interrupt digital services. Where critical civilian or military applications depend on those services, disruption may have wider economic, societal, and national-security consequences. Large, unexpected changes in data-center electricity demand can also threaten grid reliability \cite{nerc2025largeloads}.

This study focuses on data-center cooling cybersecurity. Chillers, pumps, cooling towers, sensors, and controllers form an interconnected thermal-control chain \cite{zhang2022coolingreview}. Some network-accessible measurements and control interfaces are susceptible to cyber manipulation \cite{saridou2021thermal}. A false temperature reading or altered command can change the number of chillers in operation (the active chiller count), thermal conditions, and power consumption.

Reported attacks on related thermal-control systems illustrate this risk. ICS-CERT described a 2012 intrusion into a state government facility's building-management interface that allowed an attacker to change temperature setpoints \cite{icscert2013monitor}. In January 2024, malicious Modbus commands disrupted district heating in Lviv, Ukraine, with recovery taking almost two days; Dragos assessed that FrostyGoop malware was likely involved \cite{dragos2024frostygoop}.

\subsection{Related work and research gap}

Research on data-center cooling has established methods for improving thermal and energy performance. Zhang et al.~\cite{zhang2022coolingreview} reviewed free cooling, liquid cooling, two-phase cooling, and thermal energy storage using common efficiency metrics. Wu et al.~\cite{wu2025alpha} developed AlphaDataCenterCooling, a Modelica virtual testbed validated against operational data, to evaluate cooling-plant control strategies.

Security studies address the consequences of manipulating those decisions. Chung et al.~\cite{chung2016supercomputers} used Blue Waters operating data to examine how environmental-control vulnerabilities could threaten computing services. Saridou et al.~\cite{saridou2021thermal} reviewed data-center thermal threats and proposed multivariate anomaly monitoring with a fuzzy health indicator. For grid-interactive buildings, Fu et al.~\cite{fu2021cyberattacks} modeled cyberattacks and showed that their effects can persist after manipulation ends.

For detection, Patel et al.~\cite{patel2026thermal} developed predictive monitoring and persistent-deviation alerts for data-center evaporative cooling. More generally, model-based security analysis formalizes attack detection and identification \cite{pasqualetti2013attack}, while Wu et al.~\cite{wu2023physicsgraph} combined physical knowledge, graph relationships, and temporal modeling for industrial anomaly detection. In our prior work~\cite{chen2026cusum}, cumulative-sum detectors were evaluated on manipulated chiller power traces. In this study, attacks change the temperature readings the supervisor receives or the commands the plant applies. The cooling plant model determines the resulting chiller power.

\subsection{Research questions and contributions}
Despite prior work on attack localization~\cite{olojede2026topology} and equipment fault diagnosis~\cite{yan2026motor}, a practical question remains: when an attack changes chiller power through the cooling controls, can a detector both raise an alarm and identify which variable to inspect?

To address this challenge, we develop a closed-loop attack-evaluation framework and pair Physics multiview with Physics--Control Graph--VARX (Graph--VARX for short), a graph detector based on vector autoregression with exogenous inputs. Its prediction inputs follow equipment and supervisory-control relationships. Two autoregression models with exogenous inputs (ARX), one using ridge regression (Ridge--ARX) and the other histogram-based gradient boosting (HGB--ARX), provide linear and nonlinear comparisons under matched monitoring conditions. We also evaluate each component separately to distinguish its contribution to the combined method. The study addresses three research questions:
\begin{enumerate}[label=\textbf{RQ\arabic*:},leftmargin=*]
\item How can cyber manipulation change chiller power through normal control and plant physics?
\item How effectively can causal online models detect diverse sensor and command attacks?
\item Can we localize the attack target?
\end{enumerate}

The main contributions of this paper are:
\begin{enumerate}[leftmargin=*]
\item A paired simulation study of fourteen sensor and command attack scenarios at four start times, quantifying power changes generated by the supervisory controller and cooling plant.
\item A detection and localization method that pairs physical monitoring with graph prediction: either component can raise the alarm, and Graph--VARX ranks the likely targets.
\item A common event-level assessment of detection coverage, delay, alarms during normal operation, and first-alarm target ranking, linking aggregate performance to the physical behavior of representative attacks.
\end{enumerate}

The remainder of this paper is organized as follows. \Cref{sec:system} describes the plant, data, and attacks. \Cref{sec:methods} presents the detectors, and \Cref{sec:protocol} defines the evaluation protocol. \Cref{sec:results} reports physical effects, detection, and localization. \Cref{sec:conclusions} summarizes the findings and validation needs.

\section{Cooling system, data, and attack simulation}
\label{sec:system}

\subsection{Cooling-plant physics and the closed-loop attack path}

AlphaDataCenterCooling is an open Modelica virtual testbed exported as a Functional Mock-up Unit (FMU) \cite{wu2025alpha,fmi3standard}. It models chillers, pumps, towers, valves, sensors, and water loops. An external supervisory controller (the supervisor) selects the supply-temperature setpoint and active chiller count $N$.

\begin{figure}[!thb]
 \centering
 \includegraphics[width=\linewidth]{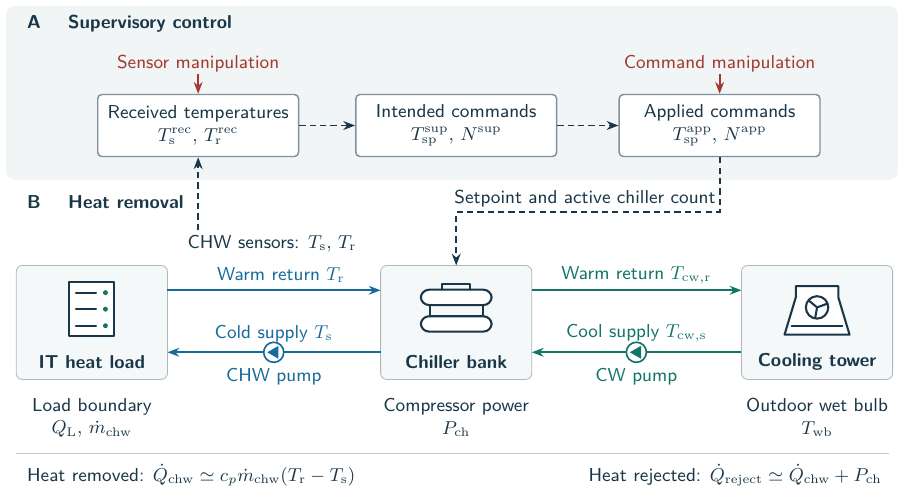}
 \caption{Closed-loop attack path. Dashed arrows in A show two steps: sensors send temperature readings to the supervisor; the supervisor sends commands to the plant. Red arrows mark where an attack can change a reading or a command. In B, blue and green arrows show chilled-water and condenser-water flow, respectively. The FMU calculates chiller power.}
 \label{fig:closed-loop-path}
\end{figure}

The chilled-water (CHW) loop absorbs server heat and carries it to the chiller evaporator. Its heat-removal rate is approximately
\begin{equation}
 \dot Q_{\mathrm{chw},k}=c_p\dot m_{\mathrm{chw},k}
 (T_{\mathrm r,k}-T_{\mathrm s,k}),
 \label{eq:chw-balance}
\end{equation}
where $k$ is a five-minute sample index, $c_p=\SI{4180}{\joule\per\kilogram\per\kelvin}$ is the specific heat of water used in the simulation, $\dot m_{\mathrm{chw}}$ is chilled-water mass flow, and $T_{\mathrm s}$ and $T_{\mathrm r}$ are true supply and return temperatures, respectively. The compressor transfers this heat to the condenser-water (CW) loop, which rejects approximately
\begin{equation}
 \dot Q_{\mathrm{reject},k}=\dot Q_{\mathrm{chw},k}+P_{\mathrm{ch},k}
 \label{eq:heat-rejection}
\end{equation}
to the cooling towers. Here $P_{\mathrm{ch}}$ is the total electric power of all chillers (chiller power). The pumps and cooling-tower fans account for the auxiliary power $P_{\mathrm{aux}}$. Outdoor wet-bulb temperature $T_{\mathrm{wb}}$ affects the cooling towers' heat-rejection conditions. In \Cref{fig:closed-loop-path}, $Q_{\mathrm L}$ is cooling load and $T_{\mathrm{cw,s}},T_{\mathrm{cw,r}}$ are CW supply and return temperatures. Superscript ``rec'' identifies a temperature reading received by the supervisor. Superscripts ``sup'' and ``app'' distinguish the intended command issued by the supervisor from the applied command used by the plant, for both the supply-temperature setpoint $T_{\mathrm{sp}}$ and active chiller count $N$.

A sensor attack changes the temperature reading the supervisor uses to select a setpoint or active chiller count. A command attack changes what the plant applies after the supervisor has made that decision.

\subsection{Input data and cooling-load scaling}

\begin{figure}[!htb]
 \centering
 \includegraphics[width=0.99\linewidth]{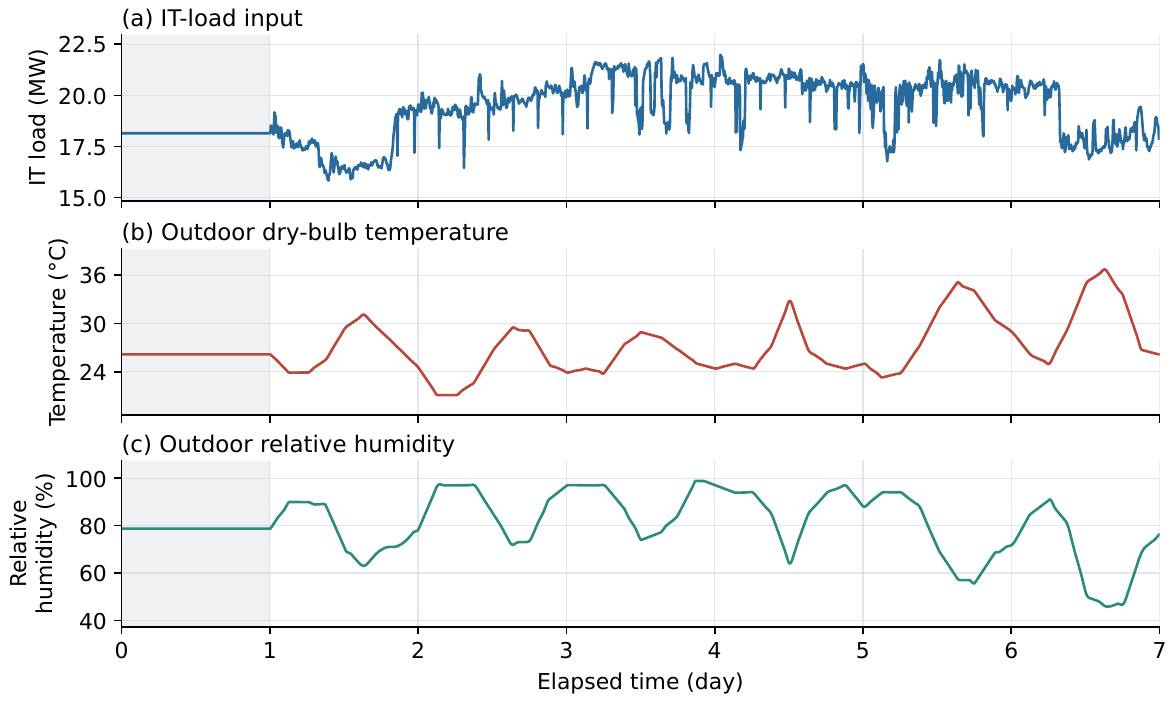}
 \caption{Seven-day input data used in this study: (a) IT load, (b) outdoor dry-bulb temperature, and (c) relative humidity. The shaded first day is warm-up.}
 \label{fig:source-data}
\end{figure}

The IT-load profile derives from public Google cluster data \cite{reiss2012google}. The study uses seven consecutive days of IT load, outdoor dry-bulb temperature, and relative humidity sampled every five minutes (2,016 intervals). We label these consecutive 24-hour periods D1 through D7, starting at the beginning of the trace. D1 is used for warm-up, D2--D4 for model development, D5 for threshold calibration, and D6--D7 for evaluation. \Cref{fig:source-data} shows these input traces.

We rescale the 16--22 MW IT load to match Alpha's lower operating loads without changing the load pattern. We choose 4.2 MW because it is close to the typical cooling load in Alpha's example data and lets the plant run with either two or three chillers as load varies. The scaled load is
\begin{equation}
 Q_{\mathrm L,k}=\alpha_L P_{\mathrm{IT},k},
 \qquad \alpha_L=\frac{4.2~\mathrm{MW}}{\operatorname{median}_{k\in\text{D2--D3}} P_{\mathrm{IT},k}}\approx 0.22016,
 \label{eq:load-scaling}
\end{equation}
where $P_{\mathrm{IT}}$ is source IT power and $Q_{\mathrm L}$ is the equivalent Alpha cooling load. This maps the D2--D3 median IT load to 4.2 MW and preserves its relative variation (3.486--4.839 MW of cooling load over seven days). With nominal chilled-water temperature difference $\Delta T_0=6$ K, the chilled-water mass flow supplied to the model is
\begin{equation}
 \dot m_{\mathrm{chw},k}=\frac{Q_{\mathrm L,k}}{c_p\Delta T_0},
 \label{eq:flow-scaling}
\end{equation}
giving 138.98--192.96 kg/s. Ambient dry-bulb temperature and relative humidity determine the outdoor wet-bulb temperature $T_{\mathrm{wb}}$ \cite{stull2011wetbulb}.

\begin{figure}[!htb]
 \centering
 \includegraphics[width=0.99\linewidth]{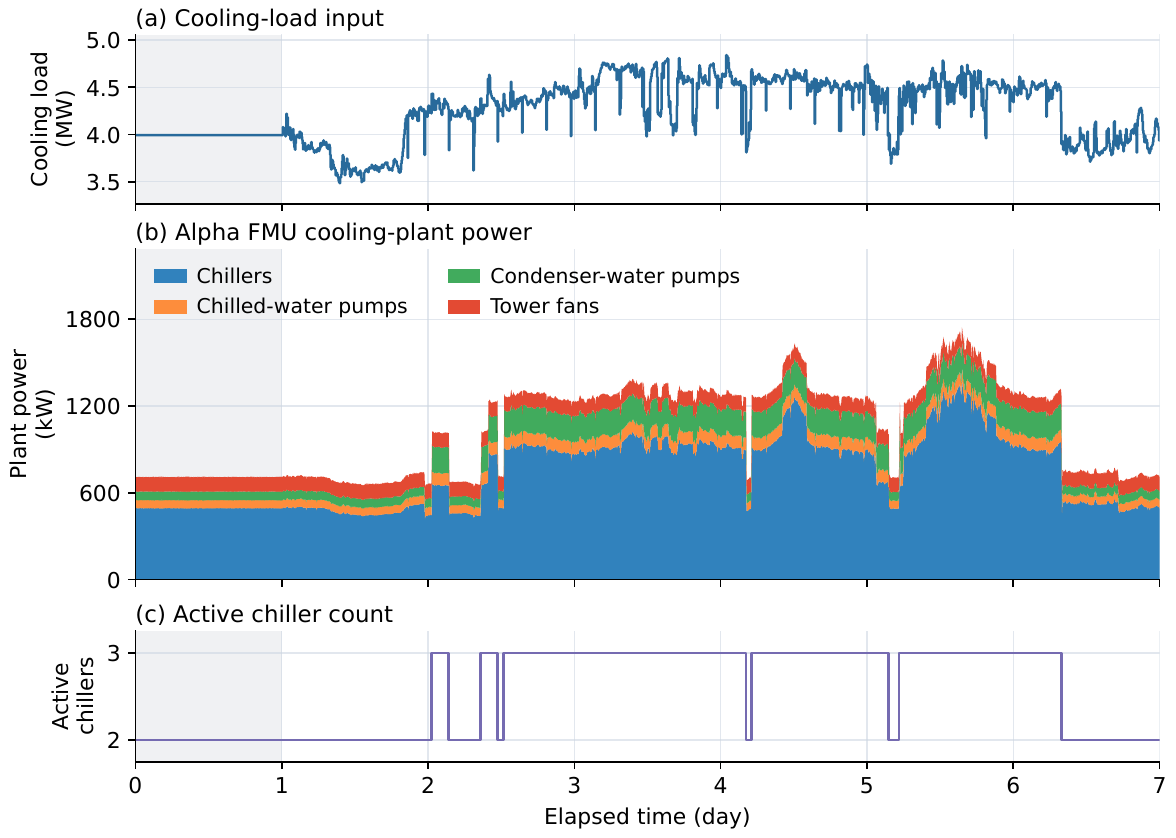}
 \caption{Attack-free operation: (a) mapped cooling-load input, (b) FMU-generated power of chillers, chilled-water pumps, condenser-water pumps, and cooling-tower fans, and (c) active chiller count. The stacked areas sum to total cooling-plant power. Power samples are recorded at five-minute interval ends; the shaded first day is warm-up.}
 \label{fig:normal-operation}
\end{figure}

\Cref{fig:normal-operation} shows the corresponding attack-free Alpha simulation. The mapped cooling load is an input; chiller, pump, and tower-fan powers are FMU outputs. The active chiller count is confirmed from individual FMU chiller powers and matches the applied command throughout. This normal run is the reference for evaluating attack effects.

\subsection{External supervisory control}

The supervisor estimates cooling load from the return-temperature reading it receives:
\begin{equation}
 \widehat Q_k=c_p\dot m_{\mathrm{chw},k}
 (T_{\mathrm r,k}^{\rec}-T_{\mathrm{nom}}),
 \label{eq:supervisor-load}
\end{equation}
where superscript ``rec'' means received by the supervisor and $T_{\mathrm{nom}}=287.15$ K ($14\,^{\circ}$C) is nominal chilled-water supply temperature. The active chiller count switches between two and three. The supervisor increases the count when estimated cooling load exceeds 4.3858 MW and decreases it when load falls below 3.9106 MW, with a 30-min minimum dwell time.

The supervisor also resets the supply-temperature setpoint:
\begin{align}
 T_{\mathrm{sp},k}^{\supv}=\operatorname{clip}\big[&T_{\mathrm{nom}}
 -0.70(T_{\mathrm s,k}^{\rec}-T_{\mathrm{nom}})\nonumber\\
 &-0.12(T_{\mathrm r,k}^{\rec}-(T_{\mathrm{nom}}+6)),
 283.15,289.15\big],
 \label{eq:setpoint-controller}
\end{align}
where $\operatorname{clip}[x,l,u]=\min(\max(x,l),u)$ and superscript ``sup'' denotes the supervisor's intended command. Higher temperature readings lower the intended setpoint. The FMU then computes the plant response to the applied command, denoted by superscript ``app''.

The different thresholds for adding and removing a chiller, together with the time it takes water temperatures to change, can prolong the response after manipulation stops.

\subsection{Threat model and fourteen attack scenarios}

The adversary can alter the chilled-water supply or return temperature reading received by the supervisor, or the supply-temperature setpoint or active chiller count applied by the plant. Load, weather, power outputs, and the supervisor's own command record are not attack surfaces in these scenarios.

For additive sensor attacks,
\begin{equation}
\begin{split}
 T_{\mathrm s,k}^{\rec}&=T_{\mathrm s,k}+\epsilon_{\mathrm s,k}+a_{\mathrm s,k},\\
 T_{\mathrm r,k}^{\rec}&=T_{\mathrm r,k}+\epsilon_{\mathrm r,k}+a_{\mathrm r,k},
\end{split}
\label{eq:sensor-attack}
\end{equation}
where $a_{\mathrm s}$ and $a_{\mathrm r}$ are attack signals. Matched Gaussian sensor-noise sequences $\epsilon_{\mathrm s}$ and $\epsilon_{\mathrm r}$ have zero mean and standard deviation 0.03 K. In a replay attack, earlier temperature readings replace current ones. In a stuck-sensor attack, the reading stays at its last pre-attack value. For command attacks, the applied commands are
\begin{equation}
 T_{\mathrm{sp},k}^{\app}=T_{\mathrm{sp},k}^{\supv}+a_{\mathrm{sp},k},
 \qquad N_k^{\app}=g_N(N_k^{\supv},a_{N,k}),
 \label{eq:command-attack}
\end{equation}
where $a_{\mathrm{sp}}$ is a setpoint bias and $g_N$ overrides the intended active chiller count. \Cref{tab:attack-catalog} distinguishes attacks on temperature readings received by the supervisor (T01--T12) from attacks on commands applied by the plant (T13--T14).

\begin{table}[!htb]
 \centering
 \caption{Fourteen D6--D7 scenarios, each run at four start times. Events last 5 h except T09 (8 h) and T10 (6 h). Signs refer to the temperature reading received by the supervisor or the command applied by the plant.}
 \label{tab:attack-catalog}
 \small
 \setlength{\tabcolsep}{3pt}
 \begin{tabularx}{\linewidth}{l>{\raggedright\arraybackslash}p{0.38\linewidth}Y}
 \toprule
 Scenario & Manipulation & Signal definition \\
 \midrule
 T01--T02 & Supply-temperature steps & $a_{\mathrm s}=+1.5,-1.5$ K \\
 T03--T04 & Return-temperature steps & $a_{\mathrm r}=+2.0,-2.0$ K \\
 T05--T06 & Common-mode biases & $a_{\mathrm s}=a_{\mathrm r}=+1.5,-1.5$ K \\
 T07--T08 & Opposite temperature biases & $(a_{\mathrm s},a_{\mathrm r})=(-0.75,+0.75),(+0.75,-0.75)$ K \\
 T09 & Slow return-temperature drift & $a_{\mathrm r}:0\rightarrow+2.0$ K \\
 T10 & Two-sensor replay & Supply and return readings from 24 samples earlier \\
 T11--T12 & Supply or return sensor stuck & Hold the respective pre-attack reading \\
 T13 & Applied setpoint bias & $T_{\mathrm{sp}}^{\app}=T_{\mathrm{sp}}^{\supv}-1.0$ K \\
 T14 & Applied chiller count override & Force $N^{\app}=3$ \\
 \bottomrule
 \end{tabularx}
\end{table}

Each attack scenario is simulated at 4, 14, 24.5, and 34 h after D6 begins. The resulting 56 scheduled attempts share the same two operating days. Each attack run is compared with a matched normal run with the same initial state, load, weather, flow, and sensor noise.

\section{Causal online detection methods}
\label{sec:methods}

The proposed method, Physics multiview + Graph--VARX, monitors the plant in two ways. Physics multiview checks physical operating relationships; Graph--VARX scores prediction errors for individual variables. Each component confirms alarms separately. At the first combined alarm, Graph--VARX ranks the variables to inspect, even if only Physics multiview has signaled.

\subsection{What the detectors can observe}

The three predictive detectors use the same thirteen monitored variables:
\begin{equation}
\begin{split}
 \vect x_k=[&Q_{\mathrm L,k},T_{\mathrm{wb},k},\dot m_{\mathrm{chw},k},
 T_{\mathrm s,k}^{\rec},T_{\mathrm r,k}^{\rec},T_{\mathrm{cw,s},k},T_{\mathrm{cw,r},k},\\
 &P_{\mathrm{ch},k},P_{\mathrm{aux},k},T_{\mathrm{sp},k}^{\supv},
 T_{\mathrm{sp},k}^{\app},N_k^{\supv},N_k^{\app}]^{\mathsf T}.
\end{split}
\label{eq:telemetry-vector}
\end{equation}
Here $T_{\mathrm s}^{\rec}$ and $T_{\mathrm r}^{\rec}$ are the chilled-water supply and return temperature readings received by the supervisor. $T_{\mathrm{cw,s}}$ and $T_{\mathrm{cw,r}}$ are the condenser-water supply and return temperatures. Both counts are active chiller count commands. Only the three predictors use both intended and applied commands; Physics multiview uses nine of the thirteen monitored variables (\Cref{tab:monitoring}).

\begin{table}[!htbp]
 \centering
 \caption{Monitored variables used by each detector. The three predictors use all thirteen variables. Physics multiview uses nine of them to construct six diagnostic features.}
 \label{tab:monitoring}
 \small
 \begin{tabularx}{\linewidth}{>{\raggedright\arraybackslash}p{0.20\linewidth}Y>{\raggedright\arraybackslash}p{0.23\linewidth}}
 \toprule
 Equipment or context & Monitored variables & Physics multiview \\
 \midrule
 Load and weather & Cooling load $Q_{\mathrm L}$; wet-bulb temperature $T_{\mathrm{wb}}$ & Load only \\
 Chilled-water loop & Flow $\dot m_{\mathrm{chw}}$; received temperatures $T_{\mathrm s}^{\rec},T_{\mathrm r}^{\rec}$ & All three \\
 Condenser-water loop & Supply/return temperatures $T_{\mathrm{cw,s}},T_{\mathrm{cw,r}}$ & Both \\
 Electrical power & Chiller power $P_{\mathrm{ch}}$; auxiliary power $P_{\mathrm{aux}}$ & Chiller power only \\
 Intended commands & Setpoint $T_{\mathrm{sp}}^{\supv}$; active chiller count $N^{\supv}$ & Not used \\
 Applied commands & Setpoint $T_{\mathrm{sp}}^{\app}$; active chiller count $N^{\app}$ & Both; previous setpoint for tracking \\
 \bottomrule
 \end{tabularx}
\end{table}

All prediction inputs precede the target sample. The common lag set is
\begin{equation}
 \mathcal L=\{1,2,6\},
 \label{eq:lags}
\end{equation}
corresponding to 5, 10, and 30 min of history. Once the current measurements are available, the predictors calculate prediction errors and Physics multiview calculates its diagnostic features. The score for sample $k$ is available at the end of the interval, $t_k+5$ min. The detectors have separate, protected records of the intended and applied commands.

Only the monitored variables in \Cref{tab:monitoring} are available online. True temperatures, the matched normal run, and attack and recovery labels are reserved for evaluation.

\subsection{Physics multiview}
\label{subsec:physics-multiview}

Physics multiview combines six diagnostic features:
\begin{align}
 v_{1,k}&=\big[c_C\dot m_{\mathrm{chw},k}(T_{\mathrm r,k}^{\rec}-T_{\mathrm s,k}^{\rec})-Q_{\mathrm L,k}\big]/10^6,
 \label{eq:physical-features}\\
 v_{2,k}&=T_{\mathrm s,k}^{\rec}-T_{\mathrm{sp},k-1}^{\app},\nonumber\\
 v_{3,k}&=T_{\mathrm r,k}^{\rec}-\left(T_{\mathrm s,k}^{\rec}+\frac{Q_{\mathrm L,k}}{c_C\dot m_{\mathrm{chw},k}}\right),\nonumber\\
 v_{4,k}&=T_{\mathrm r,k}^{\rec}-(T_{\mathrm{sp},k-1}^{\app}+6\ \mathrm K),\nonumber\\
 v_{5,k}&=\frac{P_{\mathrm{ch},k}/10^6}{\max(N_k^{\app},1)},\nonumber\\
 \qquad v_{6,k}&=T_{\mathrm{cw,r},k}-T_{\mathrm{cw,s},k}.\nonumber
\end{align}
Physics multiview uses water specific heat $c_C=4180$ J kg$^{-1}$ K$^{-1}$. Features $v_1$ and $v_3$ measure chilled-water imbalance, $v_2$ supply-temperature tracking, and $v_4$ return temperature relative to the previous applied setpoint plus a nominal 6-K rise. $v_5$ is chiller power divided by the applied chiller count and $v_6$ is condenser-water temperature difference. Units are MW for $v_1,v_5$ and K otherwise.

The features are not independent: $v_1=c_C\dot m_{\mathrm{chw}}v_3/10^6$. Normal fitting data define feature median $m_j$ and scale
\begin{equation}
 q_j=\max\big[1.4826\operatorname{MAD}(v_j),\,0.05\operatorname{SD}(v_j),\,10^{-8}\big],
 \label{eq:physical-scale}
\end{equation}
where MAD is the median absolute deviation from the median and SD is sample standard deviation. The factor 1.4826 puts MAD on the standard-deviation scale for Gaussian data. The fixed floor of $0.05\operatorname{SD}$ prevents small deviations from being overstated when MAD is near zero; $10^{-8}$ prevents division by zero. The system anomaly score is
\begin{equation}
 S_k^{\mathrm{PM}}=\sqrt{\frac{1}{6}\sum_{j=1}^{6}
 \left(\frac{v_{j,k}-m_j}{q_j}\right)^2}.
 \label{eq:physical-score}
\end{equation}
Only feature centers and scales are fitted; feature definitions and the root-mean-square score are fixed.

\subsection{Ridge--ARX and HGB--ARX}
\label{subsec:arx}

Ridge--ARX and HGB--ARX predict the eleven variables indexed by $\mathcal I=\{3,\ldots,13\}$ in \Cref{eq:telemetry-vector}. Cooling load and outdoor wet-bulb temperature are inputs only: neither receives an anomaly score or a target rank.

Each monitored variable is standardized using its mean and standard deviation during normal training:
\begin{equation}
 z_{i,k}=\frac{x_{i,k}-\mu_i}{\sigma_i},
 \qquad \sigma_i=\max[\operatorname{SD}_{\mathrm{pop}}(x_i),10^{-4}],
 \label{eq:standardization}
\end{equation}
where $\mu_i$ is the mean and $\operatorname{SD}_{\mathrm{pop}}$ is population standard deviation. Ridge--ARX and HGB--ARX use the same 39-dimensional input:
\begin{equation}
 \vect u_k=[\vect z_{k-1}^{\mathsf T},\vect z_{k-2}^{\mathsf T},
 \vect z_{k-6}^{\mathsf T}]^{\mathsf T}.
 \label{eq:arx-input}
\end{equation}
Ridge--ARX fits a separate linear model for each $i\in\mathcal I$:
\begin{equation}
 \widehat z_{i,k}=b_i+\vect w_i^{\mathsf T}\vect u_k,
 \qquad
 (\widehat b_i,\widehat{\vect w}_i)=\arg\min_{b_i,\vect w_i}
 \sum_{k\in\mathcal D_{\mathrm{fit}}}(z_{i,k}-\widehat z_{i,k})^2
 +\alpha_R\|\vect w_i\|_2^2.
 \label{eq:ridge}
\end{equation}
Here $\mathcal D_{\mathrm{fit}}$ is the set of normal training samples, $b_i$ is an unpenalized intercept, and $\alpha_R$ controls coefficient shrinkage \cite{hoerl1970ridge}. The full-input model has $11(39+1)=440$ coefficients including intercepts.

HGB--ARX replaces the linear predictor with a separate ensemble of regression trees $f_i$ per target:
\begin{equation}
 \widehat z_{i,k}=f_i(\vect u_k),\qquad i\in\mathcal I.
 \label{eq:hgb}
\end{equation}
Each ensemble reduces squared prediction error by adding trees \cite{friedman2001gbm}. Learning rate is 0.05, iteration count 180, and minimum leaf size 20; early stopping is disabled. Maximum leaf count and $L_2$ regularization are selected on normal validation data (\Cref{subsec:selection}).

\subsection{Physics--Control Graph--VARX}
\label{subsec:graph}

\begin{figure}[!htb]
 \centering
 \includegraphics[width=\linewidth]{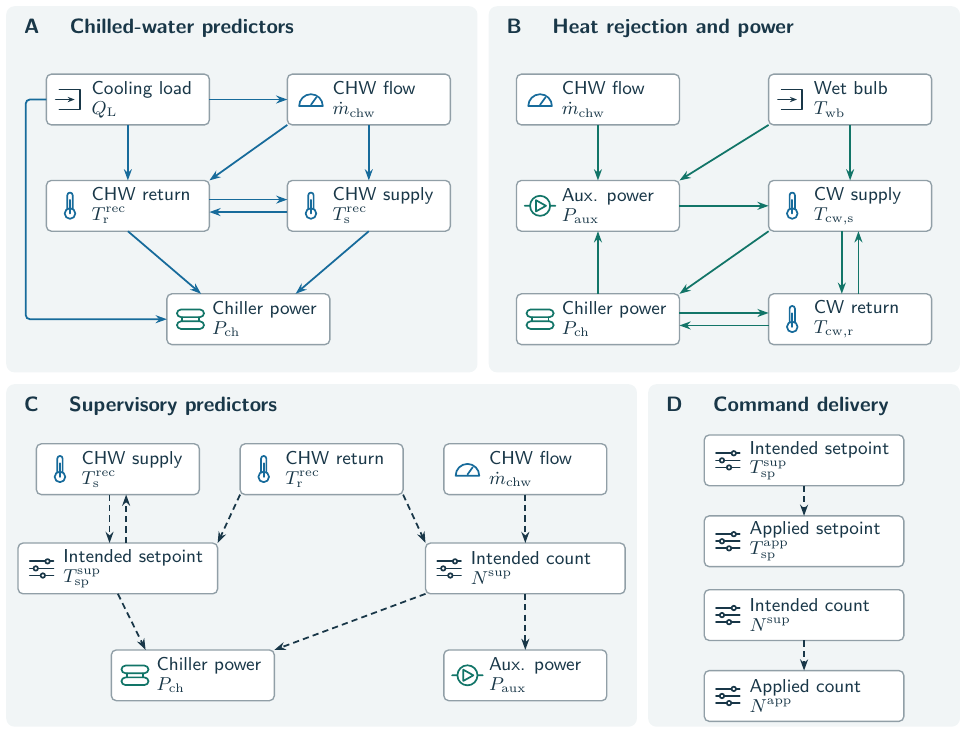}
 \caption{Prediction inputs used by Graph--VARX. Panels A and B show equipment relationships, C shows how the supervisor selects its commands, and D links each intended command to its applied command. Repeated labels denote the same node. The graph has thirteen nodes and 29 directed edges. Each predicted variable also uses its own past values (not shown).}
 \label{fig:graph}
\end{figure}

In the fixed graph $\mathcal G=(\mathcal V,\mathcal E)$, each node represents one monitored variable (\Cref{fig:graph}). An arrow $j\rightarrow i$ means that the predictor for variable $i$ can use past values of variable $j$.

\paragraph{Physical connections}
Load, flow, and water temperatures are linked through heat balance; load and chilled- and condenser-water temperatures help predict chiller power. Wet-bulb temperature helps predict condenser-water supply temperature and auxiliary power. Chiller power and condenser-water temperatures are linked through heat rejection.

\paragraph{Control connections}
Past supply and return temperature readings help predict the intended setpoint; past return temperature and flow help predict the intended active chiller count. Each intended command helps predict its applied command. The intended setpoint also helps predict supply temperature and chiller power, and the intended count helps predict chiller power and auxiliary power. The applied commands do not predict other variables, but each still uses its own past values.

For example, suppose the intended active chiller count is two but the plant applies a count of three. Ridge--ARX can use the past applied count to predict chiller power. Graph--VARX uses the past intended count instead.

Let $\operatorname{Pa}(i)=\{j:(j\rightarrow i)\in\mathcal E\}$ and $\mathcal P_i=\operatorname{Pa}(i)\cup\{i\}$. For each monitored target,
\begin{equation}
 \widehat z_{i,k}=b_i+
 \sum_{\ell\in\mathcal L}\sum_{j\in\mathcal P_i}
 \beta_{ij\ell}z_{j,k-\ell},\qquad i\in\mathcal I.
 \label{eq:graph-varx}
\end{equation}
This graph-constrained vector autoregression with exogenous inputs (Graph--VARX) uses \Cref{eq:ridge}, restricted to $\mathcal P_i$ with regularization $\alpha_G$. It has 131 coefficients including eleven intercepts. Ridge--ARX is its unrestricted linear counterpart. All three predictors score prediction errors.

\subsection{Common prediction scoring, alarms, and target ranking}
\label{subsec:score-localization}

For each predictive method and target $i$, the prediction error on the standardized scale is $e_{i,k}=z_{i,k}-\widehat z_{i,k}$. Errors on the normal training samples define
\begin{equation}
 c_i=\operatorname{median}(e_i),~~
 d_i=\max[1.4826\operatorname{MAD}(e_i),0.08],~~
 s_{i,k}=\frac{|e_{i,k}-c_i|}{d_i}.
 \label{eq:node-score}
\end{equation}
The median corrects normal prediction bias; dividing by the robust scale makes anomaly scores comparable across variables. The lower bound prevents a small normal training error from producing a very large score.

Let $\mathcal T_3(k)$ contain the indices of the three largest node anomaly scores among the eleven monitored targets. The system anomaly score is
\begin{equation}
 S_k=\frac{1}{3}\sum_{i\in\mathcal T_3(k)}s_{i,k}.
 \label{eq:system-score}
\end{equation}
Physics multiview instead uses \Cref{eq:physical-score}; all four methods share the following threshold and confirmation rules.

For a method-specific threshold $\eta$, the threshold indicator $B_k$ and confirmed alarm state $A_k$ are
\begin{equation}
 B_k=\mathbb I(S_k>\eta),\qquad
 A_k=\mathbb I(B_k+B_{k-1}+B_{k-2}\ge2),
 \label{eq:alarm}
\end{equation}
where $\mathbb I$ equals one when its condition is true and zero otherwise. An alarm is active if at least two of the three most recent system anomaly scores exceed the threshold.

When the first confirmed alarm starts at $\widehat k$, predictive methods rank nodes using
\begin{equation}
 L_i=\max_{q\in\{0,1,2\}}s_{i,\widehat k-q},\qquad i\in\mathcal I.
 \label{eq:first-alarm-localization}
\end{equation}
Graph--VARX scores each of the eleven target nodes at every five-minute sample, whether or not it raises an alarm. Physics multiview does not rank nodes. The combined alarm is active whenever at least one component has a confirmed alarm. When this state changes from inactive to active, we rank nodes by $L_i$, from highest to lowest, at that same sample. For comparison, we also read the Ridge--ARX ranking at that time.

\begin{algorithm}[!htb]
\caption{Online detection and first-alarm localization with Physics multiview + Graph--VARX}
\label{alg:online}
\small
\textbf{Stored inputs:} fitted graph predictors, normal-data standardization and scoring parameters, the two calibrated thresholds, and past monitored values.\\
\textbf{At each five-minute sample $k$:}
\begin{enumerate}[leftmargin=*,itemsep=2pt,topsep=3pt]
\item Receive and standardize the thirteen monitored values.
\item Score the six physical features using \Cref{eq:physical-score}.
\item Predict each of the eleven targets from its own and its graph parents' values at lags 1, 2, and 6. Compute node scores using \Cref{eq:node-score}; average the largest three to obtain the graph score.
\item For each component, confirm an alarm if at least two of its last three scores exceed its own threshold.
\item If either component is in alarm and neither was in alarm at the previous sample, rank the targets using the current and previous two graph node scores as in \Cref{eq:first-alarm-localization}.
\item Update the history buffer; leave fitted parameters and threshold fixed.
\end{enumerate}
\textbf{Outputs:} graph node scores and combined alarm state every five minutes; ranked candidates at alarm onset.
\end{algorithm}

\section{Experimental protocol}
\label{sec:protocol}

\subsection{Chronological data use and parameter selection}
\label{subsec:selection}

\Cref{tab:split} assigns the seven-day sequence to fitting, validation, calibration, and evaluation.

\begin{table}[!htbp]
 \centering
 \caption{Chronological protocol. Time is measured from the start of D1. Only normal data are used to fit the predictors and estimate the centers and scales for diagnostic features and prediction errors.}
 \label{tab:split}
 \small
 \begin{tabularx}{\linewidth}{llll}
 \toprule
 Period & Hours & Samples & Use \\
 \midrule
 D1 & $[0,24)$ & 288 & Plant/controller warm-up \\
 D2--D3 & $[24,72)$ & 576 & Candidate-model fitting \\
 D4 & $[72,96)$ & 288 & Select by normal prediction error \\
 D2--D4 & $[24,96)$ & 864 & Refit models and estimate scales \\
 D5 & $[96,120)$ & 288 & Calibrate thresholds on normal data \\
 D6--D7 & $[120,168)$ & 576 & Evaluate normal run and 56 attack runs \\
 \bottomrule
 \end{tabularx}
\end{table}

We standardize the inputs using normal data from D2--D3. For each predictor, we select the settings that minimize root-mean-square error (RMSE) on normal D4 data. The eleven standardized prediction targets have equal weight:
\begin{equation}
 \operatorname{RMSE}_{\mathrm{D4}}=
 \sqrt{\frac{1}{11|\mathcal D_4|}
 \sum_{k\in\mathcal D_4}\sum_{i\in\mathcal I}
 (z_{i,k}-\widehat z_{i,k})^2}.
 \label{eq:selection-rmse}
\end{equation}
Ridge--ARX and Graph--VARX each search $\alpha\in\{0.01,0.1,1,10\}$. HGB--ARX searches maximum leaf count in $\{7,15\}$ and $L_2$ regularization in $\{0.1,1,10\}$, giving six candidates. Selected settings are $\alpha_R=1$, $\alpha_G=0.01$, and a maximum of 7 leaves for HGB--ARX with regularization 10. Their D4 RMSEs are 0.3860, 0.3851, and 0.4465.

We refit the models and estimate standardization parameters, prediction-error statistics, and diagnostic-feature statistics using normal data from D2--D4. Lags, score definitions, and 2-of-3 confirmation are fixed.

\subsection{Normal-only thresholds and paired evaluation}

Each method calibrates its own threshold from its 288 D5 normal scores. If their sorted values are $S_{(1)}\le\cdots\le S_{(m)}$, define $h=(m-1)0.99$, $j=\lfloor h\rfloor$, and $\gamma=h-j$. The ordinary linearly interpolated 99th percentile is
\begin{equation}
 \eta=(1-\gamma)S_{(j+1)}+\gamma S_{(j+2)},
 \label{eq:threshold}
\end{equation}
with the natural endpoint convention. The resulting thresholds are 1.86 for Physics multiview, 7.12 for Ridge--ARX, 15.95 for HGB--ARX, and 7.59 for Graph--VARX.

Models and thresholds remain fixed throughout D6--D7.

Recovery is assessed against the matched normal run, starting 12 h after manipulation ends. Recovery requires the attack run and the matched normal run to have the same applied chiller count and differences within the following limits for twelve consecutive samples: 0.1 K for supply temperature, 20 kW for chiller power, 25 kW for total cooling power, and 0.15 K for condenser-water temperatures. If no such interval occurs before the record ends, we record the recovery time as unknown (right-censored).

\subsection{Evaluation metrics and verification}

\paragraph{Physical impact}
For each attack window, we compare chiller power in the attack run and the matched normal run at the same sample. The mean difference $P_{\mathrm{ch}}^{\mathrm{atk}}-P_{\mathrm{ch}}^{\mathrm{nor}}$ gives the mean change in chiller power; the sum of the differences multiplied by $5/60$ h gives the change in chiller electricity use. We also count samples for which the applied chiller count differs between the two runs.

\paragraph{Event detection}
Let $k_e$ be the first observable change during attack $e$, and $k_e^{\mathrm{stop}}$ the end of its scheduled window. A change is observable if a temperature reading or applied setpoint differs from its unmodified value by at least 0.05 K, or if the attack changes the applied chiller count. For T09, the first observable change occurs 15 min after the attack starts. Two scheduled T14 attempts leave the applied count unchanged throughout; neither is an observable event. An event is detected only if a confirmed alarm starts ($A_k=1$, $A_{k-1}=0$) in $[k_e,k_e^{\mathrm{stop}})$. If the first such alarm starts at sample $\widehat k_e$, its result is available at the end of that interval, so the detection delay is
\begin{equation}
 d_e=(\widehat k_e+1-k_e)\,5\ \mathrm{min}.
 \label{eq:delay}
\end{equation}
We report detections both out of 54 observable events and out of all 56 scheduled attempts. We also report how many events are detected within 15 and 60 min. Delay summaries include only detected events.

\paragraph{Normal alarm burden}
On the two-day normal run (D6--D7), we count how many confirmed alarms start per day and calculate the percentage of time an alarm is active.

\paragraph{First-alarm target localization}
For predictive methods, Hit@$K$ counts events with at least one attacked variable among the first $K$ candidates from \Cref{eq:first-alarm-localization}, divided by the 54 observable events. An observable event with no new confirmed alarm receives zero credit. Mean reciprocal rank (MRR) averages the inverse rank of the highest-ranked attacked variable. For attacks on both temperatures, either attacked temperature can satisfy Hit@$K$.

As a check on the evaluation, alarm decisions and target rankings were independently reconstructed from the saved scores.

\section{Results and discussion}
\label{sec:results}

\subsection{Physical consequences of cyberattacks}
\label{subsec:physical-results}

\begin{figure}[!htb]
 \centering
 \includegraphics[width=0.98\linewidth]{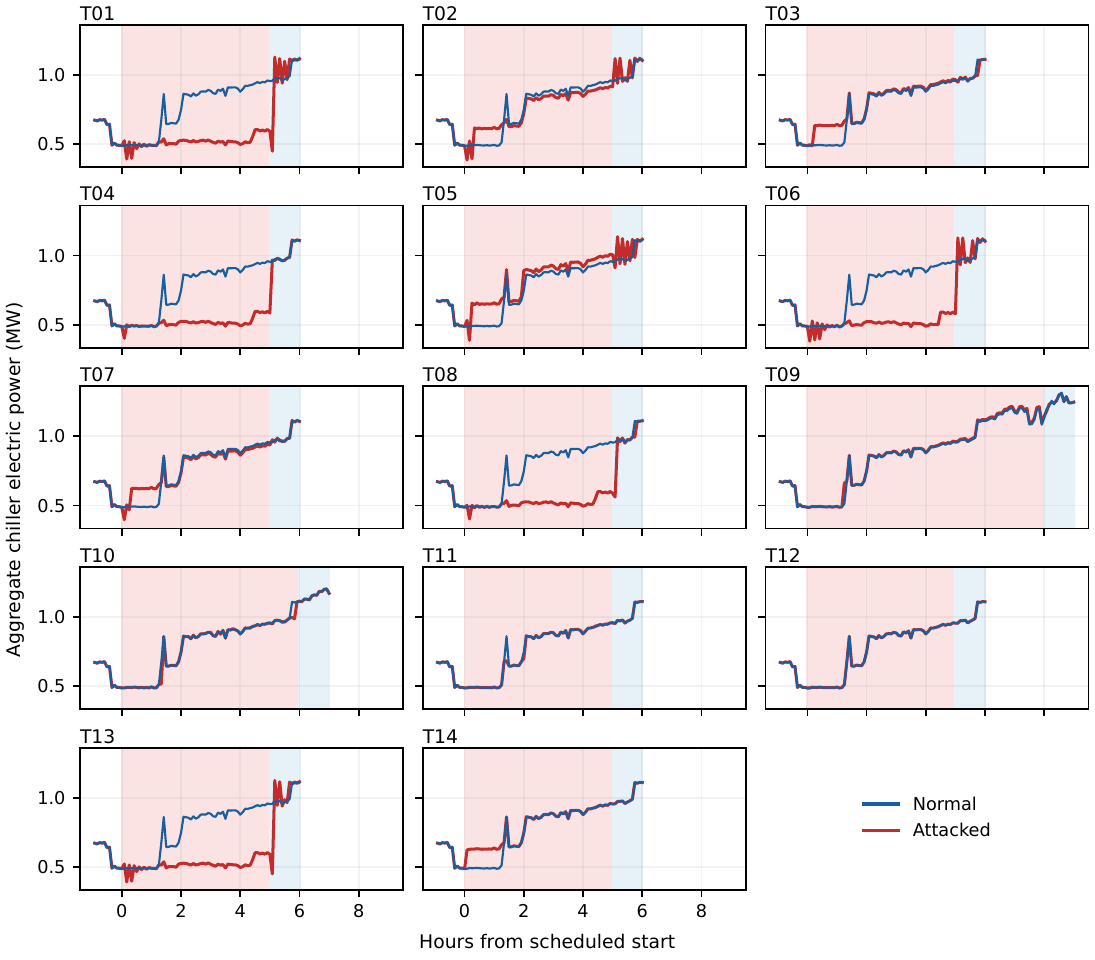}
 \caption{Chiller power around each attack at the 4-h start. Blue solid curves show the matched normal run; red curves show the attack run, with blue drawn in front where they overlap. Pink shading marks manipulation; blue shading marks post-attack observation.}
 \label{fig:attack-power}
\end{figure}

Across the four start times, the mean change in chiller power during an attack ranges from $-670.3$ to $+562.1$ kW. \Cref{fig:attack-power} shows the runs at the first start time, including the hour before and the hour after each attack.

T05 preserves the difference between the supply and return temperature readings but changes the absolute temperatures used by the supervisor. Mean chiller power rises by 43.6--562.1 kW and chiller electricity use by 0.218--2.810 MWh, depending on the start. A check based only on this temperature difference cannot detect the common bias.

T14 forces three chillers. Mean chiller power increases by 34.9 and 506.9 kW at the first and last starts; at the other two starts the command is already three throughout the window. Even the sign can change: T02 reduces mean chiller power by 65.8 kW at one start and raises it by 452.6 kW at another.

T10--T12 have small mean changes in chiller power (less than 6 kW in magnitude at all starts). A large change in chiller power is therefore not a reliable indicator for these scenarios.

\subsection{Online attack detection}
\label{subsec:detection-results}

\begin{figure}[!htb]
 \centering
 \includegraphics[width=\linewidth]{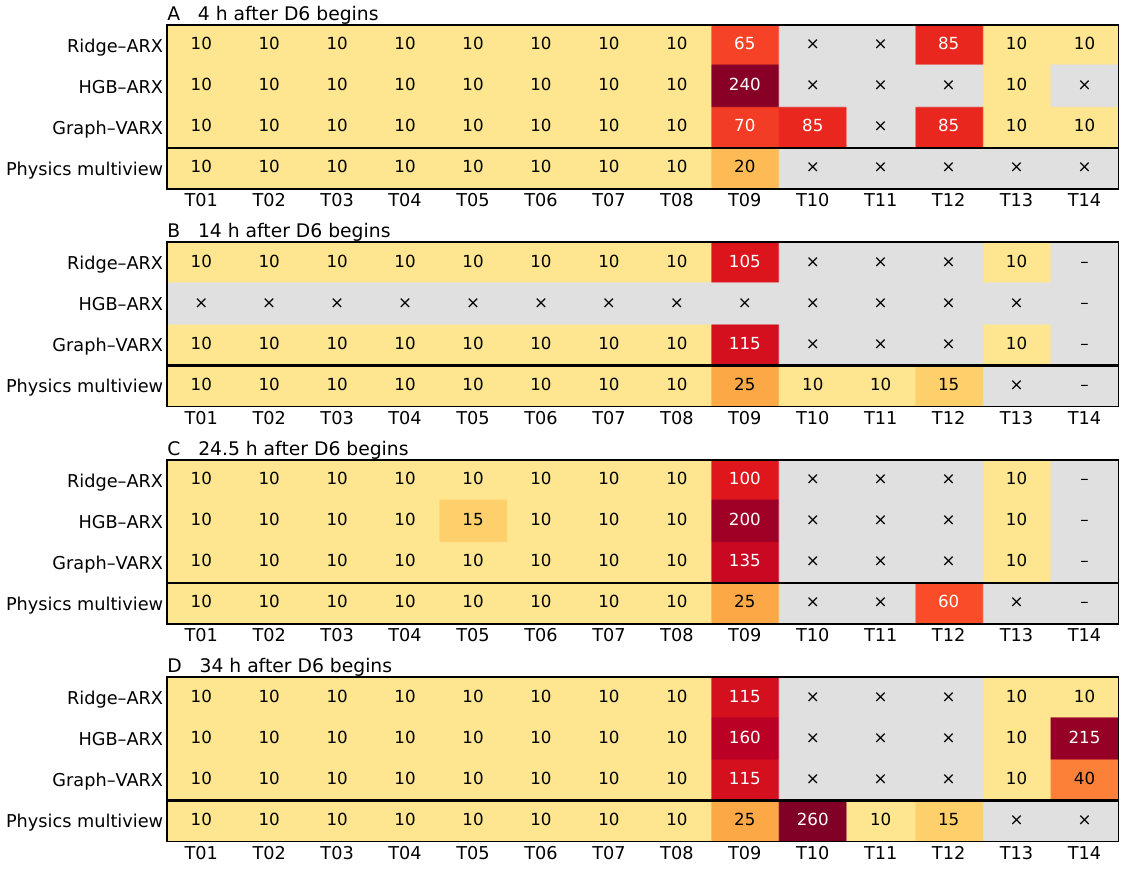}
 \caption{Detection delay in minutes at each of the four start times. Each number gives the time from the first observable change to the end of the sample when a new alarm is confirmed. A cross marks an observable event that was not detected; a dash marks an attempt with no observable change. Colors use a logarithmic scale.}
 \label{fig:event-delays}
\end{figure}

\Cref{tab:detection} summarizes detection and alarms during normal operation; \Cref{fig:event-delays} shows the delays separately at each start. All methods have a 10-min median delay among detections, which hides substantial differences for drift and replay. The proposed method detects 51/54 observable events (51/56 scheduled), missing one T10 replay and two T11 stuck-supply events. If we exclude alarms that start at the same sample in the matched normal run, the count falls to 49/54.

\begin{table}[!htb]
 \centering
 \caption{Detection and alarms during normal operation. Detection counts are out of 54 observable events (56 scheduled attempts). The last two columns give the number of alarms starting per day and the percentage of time in alarm on the two-day normal run. For the proposed method, an alarm starts when either component confirms an alarm while the combined alarm was previously inactive.}
 \label{tab:detection}
 \small
 \setlength{\tabcolsep}{3pt}
 \begin{tabularx}{\linewidth}{Yccccc}
 \toprule
 Method & Detected & $\le15$ min & $\le60$ min & \shortstack{Alarm starts\\per normal day} & \shortstack{Normal alarm\\time (\%)} \\
 \midrule
 Physics multiview & 43 & 37 & 42 & 0.0 & 0.000 \\
 Ridge--ARX & 43 & 38 & 38 & 0.5 & 0.174 \\
 HGB--ARX & 31 & 27 & 27 & 1.0 & 9.722 \\
 Physics--Control Graph--VARX & 44 & 37 & 38 & 0.5 & 0.174 \\
\leavevmode Physics multiview + Graph--VARX (proposed) & 51 & 42 & 48 & 0.5 & 0.174 \\
 \bottomrule
 \end{tabularx}
\end{table}

\paragraph{Physical and temporal monitoring are complementary}
Physics multiview detects T09 drift in 20--25 min at all four starts, versus 65--115 min for Ridge--ARX and 70--135 min for Graph--VARX. HGB--ARX detects three of the four, in 160--240 min. Replay T10 is less consistent: Physics multiview detects it in 10 and 260 min at two starts and misses it at the other two.

Physics multiview misses both observable T14 overrides. Ridge--ARX and Graph--VARX detect both; HGB--ARX detects one. Physics multiview uses chiller power divided by the applied chiller count, but not the intended count. The three predictors use both commands.

\paragraph{Graph--VARX detects one more event than Ridge--ARX with fewer coefficients}
Graph--VARX detects 44/54 observable events and Ridge--ARX detects 43/54; Ridge--ARX detects one more within 15 min (38 versus 37). Both produce one five-minute alarm during the normal run. The graph uses about 70\% fewer coefficients (131 versus 440). Physics multiview detects 43/54 with no confirmed alarm during the normal run.

\paragraph{HGB--ARX alarms persist during normal operation}
The two HGB--ARX alarms during the normal run last 50 and 230 min. Condenser-water temperatures and chiller power have the largest node anomaly scores. In panel B of \Cref{fig:event-delays}, the HGB--ARX alarm is already active before the attacks begin. No attack triggers a new alarm, so none is counted as detected.

\subsection{First-alarm target localization and case interpretation}
\label{subsec:localization-results}

\Cref{tab:localization} compares localization at the predictors' own alarms and at the combined alarm across the same 54 observable events. At the first confirmed alarm of each predictor, Ridge--ARX and Graph--VARX both place an attacked node in the top three in 41 attempts; the graph ranks it first in 29, versus 23 for Ridge--ARX.

\begin{table}[!htb]
 \centering
 \caption{First-alarm target localization across 54 observable events. Individual predictors rank targets at their own first alarm. In the proposed method, Graph--VARX ranks targets at the first combined alarm, whichever component triggers it. Missed events score zero; Hit@3 requires an attacked target among the first three nodes.}
 \label{tab:localization}
 \begin{tabularx}{\linewidth}{Yrrr}
 \toprule
 \leavevmode Method & Hit@1 & Hit@3 & MRR \\
 \midrule
 Ridge--ARX & 23/54 & 41/54 & 0.550 \\
 HGB--ARX & 18/54 & 30/54 & 0.409 \\
 Physics--Control Graph--VARX & 29/54 & 41/54 & 0.632 \\  \leavevmode Physics multiview + Graph--VARX (proposed) & 34/54 & 49/54 & 0.742 \\
 \bottomrule
 \end{tabularx}
\end{table}

\begin{figure}[!htb]
 \centering
 \includegraphics[width=\linewidth]{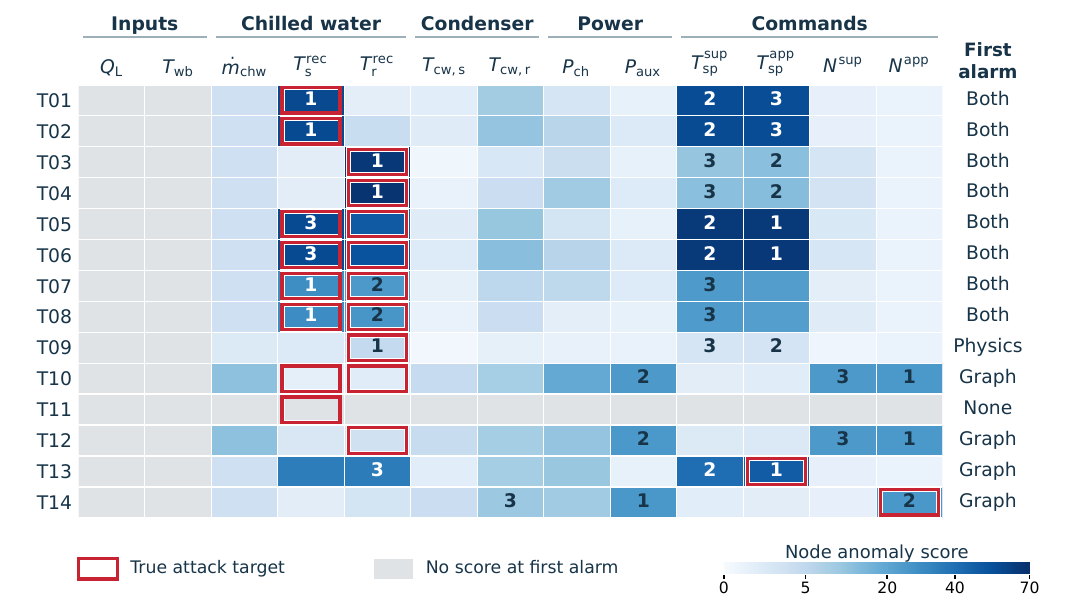}
 \caption{Graph--VARX node anomaly scores at the first combined alarm for each attack at start A. Darker blue means a higher score on a shared square-root color scale. Each score is the maximum over the alarm sample and the preceding two samples. Numbers mark the three highest-scoring nodes (1 = highest); red boxes mark all true targets. Gray cells have no first-alarm score: load and weather are inputs only, and neither detector raised a new alarm for T11. The last column identifies which detector triggered the alarm: Physics multiview, Graph--VARX, or both.}
 \label{fig:start-a-ranks}
\end{figure}

\Cref{fig:start-a-ranks} shows all fourteen attacks at the first scheduled start (panel A of \Cref{fig:event-delays}). The proposed method alarms in 13 of 14 events and ranks at least one attacked variable first in 8 and among the top three in 11. For T09, Physics multiview alone triggers the alarm, yet the graph ranks the attacked return-temperature reading first. For T10 and T12, the graph alarms at the same time as in the matched normal run and ranks the attacked readings outside the top three.

\begin{figure}[!htb]
 \centering
 \includegraphics[width=0.9\linewidth]{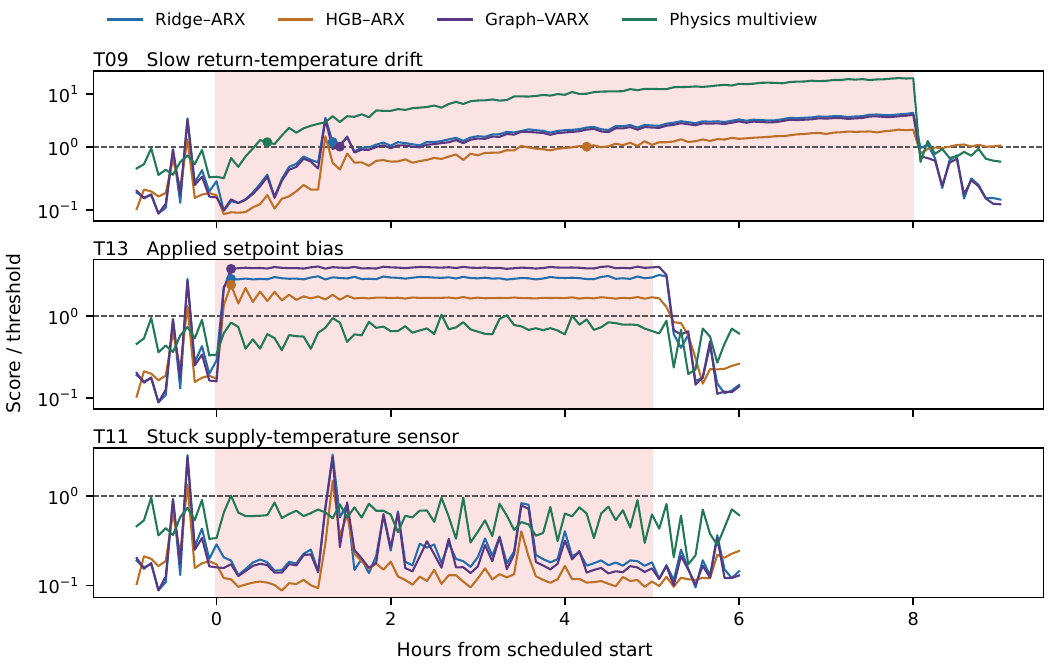}
 \caption{System anomaly scores at the 4-h start: return-temperature drift (T09), applied setpoint bias (T13), and stuck supply-temperature sensor (T11). Each score is divided by its detector's threshold, so the dashed line at one marks the threshold. The vertical axes use a symmetric-log scale. Pink shading marks the attack window; each dot marks the end of the sample when the detector first confirms a new alarm during the observable event. All three predictors detect T13; none of the four detectors detects T11 at this start.}
 \label{fig:cases}
\end{figure}

\Cref{fig:cases} illustrates drift T09, command attack T13, and the undetected stuck-supply sensor attack T11 at the 4-h start. At the first combined alarm, using the same sample for both rankings, Graph--VARX ranks an attacked node first in 34/54 observable events versus 27/54 for Ridge--ARX; both reach 49/54 in the top three.

In the eleven cases where Physics multiview triggers the first combined alarm while Graph--VARX has no active alarm, the graph still places a true target first in eight and in the top three in all eleven. For T09, it ranks received return temperature first at the first Physics multiview alarm at each start time. For T13 at the 4-h start, all three predictors detect the command change in 10 min and rank the applied setpoint first.

For T14 at the same start, Ridge--ARX ranks applied count first, whereas Graph--VARX ranks auxiliary power first and applied count second.

\section{Conclusions}
\label{sec:conclusions}

Sensor and command attacks can increase or decrease chiller power through normal plant control. The proposed method detects 51 of 54 observable events and places an attacked variable in the top three in 49 of them. Either detector can trigger localization because the graph scores its targets independently of its alarm. At all eleven alarms triggered by Physics multiview alone, the graph ranks an attacked variable in the top three.

All four start times use the same two previously evaluated days on one simulated plant. The simulation uses scaled load, flow proportional to load, and protected command records. The node rankings identify variables to inspect; distinguishing attacks from equipment faults requires additional evidence.

Testing on longer, unseen operating periods at other plants would show how detection and false alarms vary across sites and seasons. We will also study equipment faults in data-center cooling systems to test whether the detectors can distinguish these faults from cyberattacks.

\section*{Data availability}
The code and datasets used in this study are publicly available at \url{https://github.com/Hannan-Chen/resilient-datacenter-cooling}.
\section*{AI assistance declaration}
AI tools were used to assist with code development and manuscript writing. The authors take full responsibility for the final code and manuscript.

\bibliographystyle{elsarticle-num}
\bibliography{references}
\end{document}